\documentclass[aps,prd,reprint,amsmath,amssymb,nofootinbib,floatfix]{revtex4-2}
\usepackage[T1]{fontenc}
\usepackage{graphicx,bm}
\usepackage[hidelinks]{hyperref}
\newcommand{\tr}{^{\mathsf T}}
\newcommand{\mc}{\mathcal M}
\newcommand{\normal}{\mathcal N}

\begin{document}
\title{Normalized WDM Inference for Gravitational-Wave Data with Noise Power Jumps Across Gaps}

\author{Jian-Ming Yan}
\email{yanjm@ucas.ac.cn}
\affiliation{School of Fundamental Physics and Mathematical Sciences, Hangzhou Institute for Advanced Study, University of Chinese Academy of Sciences, Hangzhou 310024, China}

\author{Zong-Kuan Guo}
\email{guozk@itp.ac.cn}
\affiliation{School of Fundamental Physics and Mathematical Sciences, Hangzhou Institute for Advanced Study, University of Chinese    Academy of Sciences, Hangzhou 310024, China}
\affiliation{Institute of Theoretical Physics, Chinese Academy of Sciences (CAS), Beijing 100190, China}
\affiliation{University of Chinese Academy of Sciences (UCAS), Beijing 100049, China}

\begin{abstract}
In the near future, space-based detectors will be able to track  gravitational-wave signals for months or even years. During a long observation, a brief interruption can leave a gap between two stretches of data with different noise levels. The wavelet gap-filling method of Pearson and Cornish can accommodate gradual changes in noise power, but a large jump across a short gap can violate its assumption that the spectrum varies little within a wavelet pixel. Our earlier adaptive gap expanding  method addresses this problem by widening the gap. However, the additional data discarded in this way sometimes can lose a lot of information. Here we show that a wavelet analysis can retain every measured sample on both sides of the gap when the same noise process persists through the interruption and only its overall amplitude changes. For a simulated binary with a gap just before merger, our analysis yields posteriors for the source parameters and noise powers that agree closely with those from an exact time-domain analysis.
\end{abstract}

\maketitle
\raggedbottom

\section{Introduction}

Future space-based gravitational-wave observatories will follow compact binaries for months or years in the millihertz band. Three planned missions use laser links between spacecraft in a triangular constellation. The Laser Interferometer Space Antenna (LISA) and Taiji will orbit the Sun, with arm lengths of about 2.5 and 3 million kilometers, respectively~\cite{LISAProposal,LISARedBook,TaijiOverview}. TianQin will use a constellation in Earth orbit with arms about $1.7\times10^5$~km long~\cite{TianQinProposal}. Galactic binaries can remain in band for much of an observing run, while massive black hole binaries sweep through the band on their way to merger. Several signals can therefore be present in the same stretch of data, and their parameters must be inferred in the presence of an uncertain noise spectrum~\cite{GlobalFit,BayesLine}.

Over a long observation, scheduled interruptions and the removal of disturbed measurements can leave gaps in the data~\cite{PearsonCornish,Baghi,LPFSensor2022}. The cost of a gap depends on where it falls. A long-lived Galactic binary can be measured over many observing segments~\cite{MissionDuration,CarrePorter}. A gap of the same duration just before a massive black hole merger can hide some of the cycles that best constrain the coalescence time~\cite{Dey2021,GapMerger,McWilliams2010,ShiRingdown}. A gap also affects the analysis of the samples that remain. In stationary noise, the Whittle likelihood weights the Fourier power at each frequency by the inverse noise spectrum~\cite{Whittle1953,Sykulski2019}. Setting the missing samples to zero introduces sharp edges in the time series and spreads power between Fourier bins~\cite{Baghi}.

Tapering the data at each edge reduces this spectral leakage, at the cost of downweighting nearby measurements~\cite{CarrePorter,Dey2021,GapMerger}. Another approach is to fill the gap. Inpainting has been used in compact-binary searches with ground-based data and in premerger searches with simulated LISA data~\cite{ZackayInpaint,CabournDaviesHarry}. For simulated TianQin data, Wang \textit{et al.} combined inpainting with noise-spectrum estimation near a massive black hole merger~\cite{WangTianQin}. Other approaches use the sparse Fourier spectrum of a Galactic binary or train a neural network to reconstruct missing data~\cite{Blelly,MaoImpute}.

Baghi \textit{et al.} drew missing samples conditional on the observed data and the current signal and noise parameters, then evaluated a Fourier-domain likelihood on the completed record~\cite{Baghi}. Integrating over the missing samples instead gives the likelihood of the observations directly~\cite{GapMerger}. Over long observations, the Galactic foreground and instrumental noise can vary~\cite{GalacticBackground,LPFTime2024,LPFTransients}, motivating a time-frequency description of the noise~\cite{Priestley1965,Dahlhaus1997}. Pearson and Cornish used Wilson--Daubechies--Meyer (WDM) wavelets for conditional gap filling~\cite{PearsonCornish,Wilson1991,Necula2012,Cornish2020}. Their likelihood uses one variance per wavelet pixel when the spectrum varies slowly within each pixel~\cite{CornishCov,WDMCov}. We consider a case that can violate this condition: the noise PSD changes sharply in amplitude across a short gap while retaining its shape. Such a change can occur when one disturbance dominates the band and its coupling changes in magnitude while the underlying fluctuations persist~\cite{GuillauminModulated}. For example, test-mass discharge can change the force from a fluctuating electric field~\cite{LPFCharge2017,LISARedBook}, and optical realignment can change how angular motion couples into the measured path length~\cite{LPFSensor2022,LPFRealign}.

In our earlier work, we used a cubic Hermite interpolant to join the two noise powers inside the gap~\cite{YanGuo}. If the jump is large and the gap is short, even a smooth transition can be steep on the time scale of a wavelet. Wavelets that overlap the transition can then have appreciably correlated coefficients. Our adaptive gap expanding (AGE) method made the transition more gradual by masking additional samples at the gap edges~\cite{YanGuo}. Near merger, that extra mask can cover the peak even when the detector recorded it.

In this paper, we propose a new method to keep every measured sample on both sides of the gap. We infer the two noise powers along with the source parameters and divide the measured residuals on each side by the corresponding trial noise amplitude before the wavelet transform. We then draw the missing noise and evaluate the WDM likelihood in the same normalized units, including the change of variables for the observed samples. Accounting for the gain change in this way leaves the wavelet variances to describe the underlying spectrum. 

In the next sections, we will explain our method in details. In Sec.~\ref{sec:background} we review gap filling and the conditions for the wavelet approximation. Section~\ref{sec:method} derives the normalized likelihood and the sampling procedure. In Sec.~\ref{sec:tests} we compare the method with AGE and an exact time-domain fit for a simulated binary with a gap just before merger.

\section{Gap filling and the wavelet approximation}\label{sec:background}

In this section, We will briefly review conditional gap filling and explain why a sharp change in noise power across a short gap poses a problem for the wavelet likelihood. A detailed treatment, including the derivation of the adaptive gap expanding AGE procedure, is given in our earlier work~\cite{YanGuo}.

\subsection{Conditional gap filling}

Setting missing samples to zero introduces sharp edges that spread power across frequencies. Bayesian data augmentation avoids these edges by drawing the missing samples conditional on the observations and the current signal and noise parameters~\cite{Baghi,PearsonCornish}. We model the noise as jointly Gaussian, an approximation motivated by the multivariate central limit theorem when many weak, nearly independent disturbances contribute to the strain. The samples can still be correlated in time.

Let $\bm r=\bm d-\bm h(\bm\theta)$ be the residual with covariance $\bm\Sigma$, and use $o$ and $m$ to denote observed and missing samples. The measured strain has distribution
\begin{equation}
 \bm d_o\sim\normal(\bm h_o,\bm\Sigma_{oo}).
 \label{eq:observed}
\end{equation}
At each augmentation step we draw the missing residual $\bm r_m$ from its conditional Gaussian distribution, with mean and covariance
\begin{align}
 \bm\mu_{m|o} &= \bm\Sigma_{mo}\bm\Sigma_{oo}^{-1}\bm r_o, \nonumber\\
 \bm\Sigma_{m|o} &= \bm\Sigma_{mm}-\bm\Sigma_{mo}\bm\Sigma_{oo}^{-1}\bm\Sigma_{om}.
 \label{eq:conditional}
\end{align}
Each draw completes the record for the transform. Integrating over the fills recovers the likelihood of the measured strain in Eq.~\eqref{eq:observed}.

\subsection{The WDM likelihood for a completed record}

Once the gap has been filled, we can transform the completed residual to evaluate the likelihood. For stationary noise, the usual Fourier-domain approximation assigns one noise variance to each frequency over the full observation~\cite{Whittle1953,Sykulski2019}. If the spectrum evolves, the noise power in a given frequency band also depends on time~\cite{Priestley1965,Dahlhaus1997}. The WDM transform resolves this time dependence and provides a convenient basis for both the likelihood and conditional gap filling~\cite{Cornish2020,PearsonCornish}.

A WDM wavelet $g_{nm}[k]$ is localized around time $t_n$ and frequency $f_m$. Its coefficient measures the contribution of the residual $r[k]$ to that time-frequency pixel,
\begin{equation}
 w_{nm}=\sum_{k=0}^{N-1}g_{nm}[k]\,r[k].
 \label{eq:wdm}
\end{equation}
For the interior frequency layers, the pixel centers are separated by $\Delta T=N_f\Delta t$ in time and $\Delta F=1/(2\Delta T)$ in frequency, where $\Delta t$ is the sampling interval. Thus, increasing $N_f$ gives finer frequency resolution and coarser time resolution. The wavelets form a real orthogonal transform $\bm W$~\cite{Wilson1991,Necula2012,WDMExplicit}.

If the noise spectrum varies little over the time and frequency extent of each wavelet, different coefficients are weakly correlated. Their covariance $\bm\Lambda=\bm W\bm\Sigma\bm W\tr$ can then be approximated by one variance $s_{nm}$ per pixel~\cite{CornishCov,WDMCov},
\begin{equation}
 \Lambda_{(nm)(n'm')}\simeq s_{nm}\,\delta_{nn'}\delta_{mm'}.
 \label{eq:diagtile}
\end{equation}
Under this approximation, the Gaussian log likelihood for the completed record takes the simple form
\begin{equation}
 -2\ln\mathcal L_{\rm WDM}
 \simeq \sum_{n,m}\left[\frac{w_{nm}^2}{s_{nm}}+\ln s_{nm}\right]
 +\mathrm{const}.
 \label{eq:backgroundwdmlike}
\end{equation}
The sum runs over the WDM coefficients. Each residual coefficient is weighted by the noise power at its own time and frequency. The same pixel variances define the covariance used to draw the missing time samples~\cite{PearsonCornish}.

\subsection{A power jump across a short gap}\label{sec:edgecov}

Suppose the PSD has the same shape on both sides of a gap but its power factor changes from $A_L$ to $A_R$. In our earlier work~\cite{YanGuo}, we joined the two levels inside the gap $[t_s,t_e]$ with a cubic Hermite profile,
\begin{equation}
 A_H(t)=A_L+(A_R-A_L)(3u^2-2u^3),\qquad
 u=\frac{t-t_s}{t_e-t_s}.
 \label{eq:hermite}
\end{equation}
This profile meets the two observed levels with zero slope at either end. If the gap is short and the jump is large, however, a wavelet can still span most of the change. Neighboring wavelet coefficients can then be appreciably correlated, and one variance per pixel no longer describes their joint distribution accurately.

Our AGE method makes the transition more gradual by masking additional samples when necessary. We refer the reader to Ref.~\cite{YanGuo} for the expansion criterion and its implementation. Near merger, this extra mask can cover measured cycles that constrain the coalescence time. In Sec.~\ref{sec:method} we show how to keep the physical gap unchanged by accounting for the gain change before taking the wavelet transform.

\section{Normalized WDM Inference}\label{sec:method}

Rescaling the residuals before the wavelet transform requires a noise amplitude on each side of the gap. Since both amplitudes are unknown, we must repeat the rescaling as we fit them. In this section, We will show how to draw the missing noise in normalized units and how the change of scale enters the likelihood when we update the signal and noise parameters.

\subsection{Normalizing the observed residuals}

Suppose the same noise process $x[k]$ persists across the gap, but its coupling to the strain changes. We model the data as~\cite{GuillauminModulated,CornishModulated}
\begin{equation}
 d[k]=h[k;\bm\theta]+\sqrt{A[k]}\,x[k].
 \label{eq:model}
\end{equation}
The underlying process is zero-mean Gaussian with covariance $\bm K$. Its spectral normalization is fixed. The power factor $A[k]$ equals $A_L$ on the observed samples before the gap and $A_R$ on those after it. For a sample $i$ on the left and $j$ on the right the noise covariance is $\sqrt{A_L A_R}\,K_{ij}$. This assumes that the same fluctuations continue through the interruption. Estimates of the two PSDs alone cannot establish this correlation.

Let $\bm\vartheta=(\bm\theta,A_L,A_R)$ and let $\bm D_o$ be diagonal with entries $\sqrt{A_L}$ or $\sqrt{A_R}$ at the corresponding observed times. For each trial $\bm\vartheta$ we subtract its waveform from the measured strain and normalize the residual in the time domain,
\begin{equation}
 \bm z_o(\bm\vartheta)=\bm D_o^{-1}\bigl[\bm d_o-\bm h_o(\bm\theta)\bigr].
 \label{eq:normalize}
\end{equation}
If the true powers were known and $x$ were stationary, this rescaling would recover stationary noise on the observed samples at the true waveform. In the fit, however, $A_L$ and $A_R$ are noise parameters sampled together with $\bm\theta$. To see what this means, take the true waveform, denote the injected powers by $A_{L,*}$ and $A_{R,*}$, and apply trial powers to that same record. If the underlying process has the same variance on both sides, the ratio of the expected normalized residual powers is
\begin{equation}
 \frac{A_{R,*}/A_R}{A_{L,*}/A_L}=\frac{R_*}{R},
 \qquad R=\frac{A_R}{A_L},\quad R_*=\frac{A_{R,*}}{A_{L,*}} .
 \label{eq:trialratio}
\end{equation}
A trial ratio that is too small leaves excess power on the right. This changes the boundary residuals that enter the conditional mean of the fill. The trial model itself still predicts covariance $\bm K_{oo}$ for the normalized observed noise. The likelihood measures how well the rescaled residual agrees with that prediction.

If the underlying noise is stationary, a stationary Gaussian likelihood can score every trial in Eq.~\eqref{eq:normalize}. We use WDM so that the fill and the likelihood can share a time-dependent noise spectrum, for example when the Galactic foreground varies over the observation~\cite{GalacticBackground}. After normalization, the accuracy of the diagonal approximation depends on how much the underlying spectrum varies across a wavelet pixel~\cite{CornishCov,WDMCov}.

\subsection{The likelihood in normalized units}

We sample the missing noise in normalized units and denote it by $\bm z_m$. Write $\bm z=\bm z_o\oplus\bm z_m$ in time order, and let $\phi_{\bm K}$ denote the zero-mean Gaussian density with covariance $\bm K$. The joint density of the measured strain and the normalized missing samples is
\begin{equation}
 p(\bm d_o,\bm z_m\mid\bm\vartheta)
   =\frac{\phi_{\bm K}(\bm z_o\oplus\bm z_m)}{\det\bm D_o}.
 \label{eq:augdensity}
\end{equation}
The Jacobian is $\lvert\partial\bm z_o/\partial\bm d_o\rvert=1/\det\bm D_o$ at fixed parameters. The missing coordinates are already in normalized units. Integrating over them gives
\begin{align}
 \int p(\bm d_o,\bm z_m\mid\bm\vartheta)\,d\bm z_m
 &=\frac{\phi_{\bm K_{oo}}(\bm z_o)}{\det\bm D_o} \nonumber\\
 &=\phi_{\bm D_o\bm K_{oo}\bm D_o}(\bm d_o-\bm h_o).
 \label{eq:observedidentity}
\end{align}
This is the observed-strain likelihood in Eq.~\eqref{eq:observed}. Thus a sampler targeting Eq.~\eqref{eq:augdensity} times the parameter prior recovers the observed-data posterior when the fills are discarded. The amplitude profile inside the physical gap does not enter either density.

For the wavelet calculation we apply a fixed invertible prewhitening filter $\bm F$ after normalization and set $\bm U=\bm W\bm F$. We approximate the covariance of $\bm w=\bm U\bm z$ by the pixel variances,
\begin{equation}
 \bm U\bm K\bm U\tr \simeq \bm S,\qquad
 \bm S=\operatorname{diag}\bigl(s^{(0)}_{nm}\bigr).
 \label{eq:normalizedwdm}
\end{equation}
The resulting complete time-domain precision is
\begin{equation}
 \bm Q=\bm U\tr\bm S^{-1}\bm U .
 \label{eq:q}
\end{equation}
With $\bm K$ replaced by $\bm Q^{-1}$, Eqs.~\eqref{eq:augdensity} and~\eqref{eq:observedidentity} still hold exactly for the chosen wavelet model. For our fixed filter and pixel variances, the augmented log likelihood is
\begin{align}
 -2\ln p_{\rm WDM}(\bm d_o,\bm z_m\mid\bm\vartheta)
 &=\sum_{n,m}\frac{w_{nm}^2}{s^{(0)}_{nm}} \nonumber\\
 &\quad+N_L\ln A_L+N_R\ln A_R+C .
 \label{eq:likelihood}
\end{align}
Here $N_L$ and $N_R$ count the measured samples on each side. The log-power terms follow from $2\ln\det\bm D_o$. They change whenever a noise power changes. The pixel normalization and the determinant of $\bm F$ are constant in this fit.

\subsection{Updating the fill and the parameters}

Each iteration has two steps. First we hold $\bm\vartheta$ fixed and compute $\bm z_o$ from Eq.~\eqref{eq:normalize}. Completing the square in $\bm z\tr\bm Q\bm z$ gives the conditional density of the missing time samples,
\begin{align}
 \bm z_m\mid\bm d_o,\bm\vartheta
    &\sim\normal(\bm\mu_z,\bm Q_{mm}^{-1}), \nonumber\\
 \bm Q_{mm}\bm\mu_z&=-\bm Q_{mo}\bm z_o .
 \label{eq:draw}
\end{align}
We factor $\bm Q_{mm}=\bm L\bm L\tr$, draw independent standard normal variates $\bm\gamma$, and set $\bm z_m=\bm\mu_z+\bm L^{-\mathsf T}\bm\gamma$. For the fixed reference spectrum in our test, the conditional covariance stays the same throughout the chain. The conditional mean changes with the observed residuals through Eq.~\eqref{eq:draw}. To display a fill in strain units, one can set $n_m[k]=\sqrt{A_H(t_k)}\,z_m[k]$ for each missing sample. We use $\bm z_m$ itself in the likelihood.

We then hold this same $\bm z_m$ fixed, propose new signal and noise parameters, recompute $\bm z_o$, and evaluate Eq.~\eqref{eq:likelihood}. The augmented likelihood ratio, with the prior and proposal factors, gives the Metropolis--Hastings update. After we integrate over the fills, the parameter posterior is proportional to the prior times the observed-data likelihood in Eq.~\eqref{eq:observedidentity}, with $\bm K$ replaced by $\bm Q^{-1}$. The change of variables is exact for the chosen covariance. The wavelet approximation enters when we represent $\bm K$ by $\bm Q^{-1}$. Every sample measured outside the physical gap enters the fit. With a fixed reference covariance and mask, one can also use the marginal likelihood directly and draw fills afterwards.

\section{Numerical tests}\label{sec:tests}

We simulate a week of strain from a massive black hole binary and double the noise power across a gap. We first compare normalized WDM with the exact time-domain likelihood on the same observed samples. We fix the underlying spectral shape and infer both noise powers, which lets us check the conditional fill and the normalization of the likelihood together. We then ask how much timing information is lost when AGE widens the gap. We place the right edge of the physical gap two samples before the waveform peak. The late inspiral is still visible to the left and the peak and ringdown to the right~\cite{Dey2021,GapMerger,McWilliams2010}.

\begin{figure*}[t]
\centering
\includegraphics[width=0.93\textwidth]{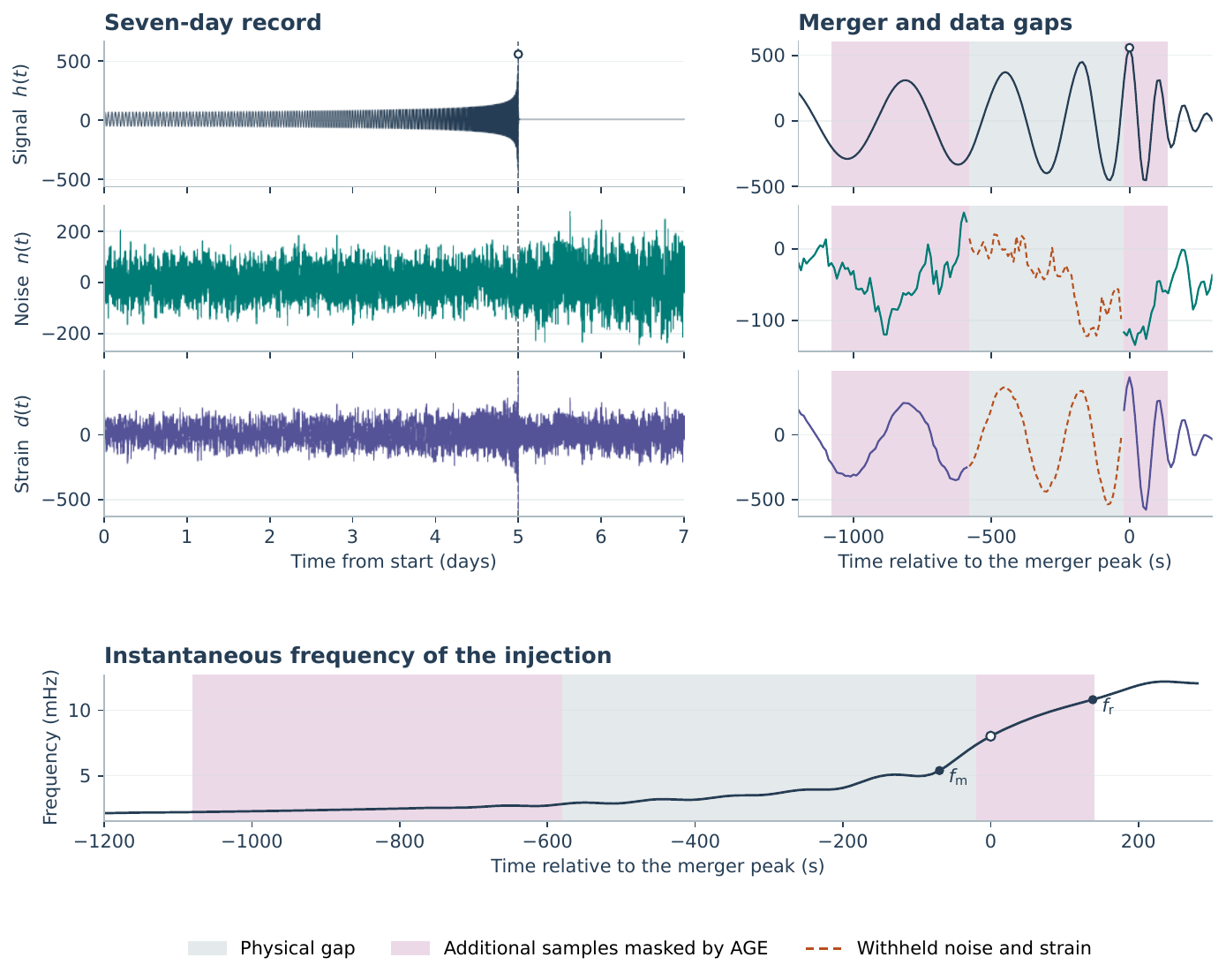}
\caption{Injected waveform, noise, and their sum over the full week (upper left) and near the merger peak at day 5 (upper right). Times in the right column and lower panel are relative to the peak. Gray shading marks the physical gap, which ends 20~s before the peak. Light purple marks the additional samples masked by leftward AGE, including its two guards. Orange dashed curves show the withheld noise and strain. The lower panel shows the instantaneous frequency while the signal envelope exceeds 10\% of its peak. Filled points mark the crossings of $f_{\rm m}$ and $f_{\rm r}$, and the open circle marks the peak.}
\label{fig:simulated_data}
\end{figure*}

\subsection{A one-week observation with a gap near merger}\label{sec:signal}

We generate seven days of strain in a single channel at intervals of $\Delta t=10$~s. The signal is the dominant quadrupole of the nonspinning PhenomA inspiral--merger--ringdown waveform~\cite{Ajith}. The injected detector-frame masses are $m_1=m_2=7.5\times10^5\,M_\odot$. The total mass is $M_0=m_1+m_2$, the symmetric mass ratio is $\eta=1/4$, and the chirp mass is $\mc_0=\eta^{3/5}M_0=6.52913\times10^5\,M_\odot$.

For positive frequencies we use
\begin{equation}
 \widetilde h(f)=C(M/M_0)^2\,T(f)B(f)e^{i\Phi(f)} .
 \label{eq:signalft}
\end{equation}
Writing $y=f/f_{\rm m}$ and $y_{\rm r}=f_{\rm r}/f_{\rm m}$, the amplitude is
\begin{equation}
 B(f)=
 \begin{cases}
 y^{-7/6}, & 0<f<f_{\rm m},\\
 y^{-2/3}, & f_{\rm m}\leq f<f_{\rm r},\\
 \dfrac{y_{\rm r}^{-2/3}}{1+4(f-f_{\rm r})^2/\sigma^2}, & f_{\rm r}\leq f<f_{\rm cut},\\
 0, & f\geq f_{\rm cut}.
 \end{cases}
 \label{eq:signalamp}
\end{equation}
At the injected mass, the merger frequency $f_{\rm m}$, ringdown frequency $f_{\rm r}$, width $\sigma$, and cutoff frequency $f_{\rm cut}$ are $(5.41,10.81,3.18,13.90)$~mHz. These frequencies scale as $M^{-1}$. The taper $T(f)$ rises from zero to one over $0.17$--$0.2312$~mHz and falls back to zero over $0.88f_{\rm cut}$--$f_{\rm cut}$. We use the quintic $u^3(10-15u+6u^2)$ at each edge, with $u$ running from zero at the outer edge to one at the inner edge.

We use the Fourier convention $\widetilde h(f)=\int h(t)e^{-2\pi i f t}\,dt$. A delay $t_{\rm off}$ then multiplies the spectrum by $e^{-2\pi i f t_{\rm off}}$. With this convention the phase used in the injection and templates is
\begin{equation}
 \Phi(f)=\phi_{\rm off}-2\pi f t_{\rm off}
   +\sum_{j\in\{0,2,3,4,6\}}p_j(\pi GMf/c^3)^{(j-5)/3}.
 \label{eq:signalphase}
\end{equation}
Here $p_j=(x_j\eta^2+y_j\eta+z_j)/\eta$, with $x_j,y_j,z_j$ from Table~1 of Ref.~\cite{Ajith} and $\eta=1/4$. Its $j=7$ coefficients vanish. The linear term corresponds to $t_0=-t_{\rm off}$ in the $+2\pi f t_0$ convention of that reference. Let $t_*$ and $\phi_*$ be the time and phase of the reference envelope peak when the Fourier offsets are zero. We use $t_{\rm off}=t_c-(M/M_0)t_*$ and $\phi_{\rm off}=\phi_c-\phi_*$, with injected wave phase $\phi_{c,0}=0$ and coalescence time $t_{c,0}=432\,000$~s, five days after the start of the record. We apply the time shift on a 28-day Fourier grid, inverse transform, and retain the seven-day observation. Doubling the synthesis period to 56 days changes the retained injection by less than $5\times10^{-8}$ in relative $L^2$ norm.

\begin{figure*}[t]
\centering
\includegraphics[width=0.76\textwidth]{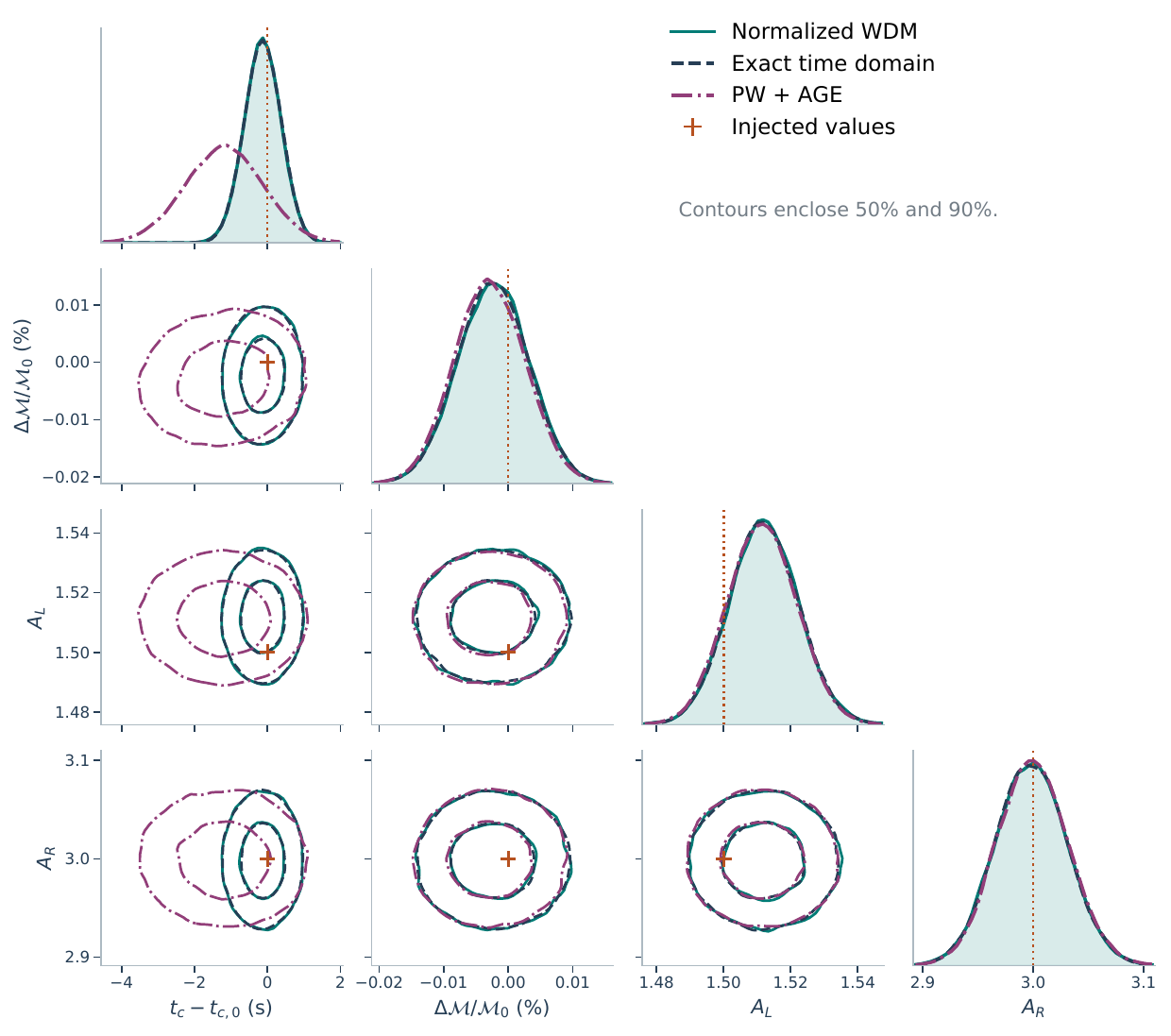}
\caption{Fixed-phase posteriors for the gapped record in Fig.~\ref{fig:simulated_data}. Solid teal curves show the normalized WDM fit, dash-dotted purple curves show prewhitened AGE with leftward expansion, and dashed dark curves show the exact time-domain reference on the physical mask. Contours enclose 50\% and 90\% of each two-parameter posterior. Orange marks indicate the injected values.}
\label{fig:corner}
\end{figure*}

For the noise we use the one-sided spectrum of our earlier AGE study~\cite{YanGuo},
\begin{equation}
 S(f,t)=A(t)S_0(f),\qquad S_0(f)=(f^2+s^2)^{-\alpha/2}.
 \label{eq:simulationspectrum}
\end{equation}
We use the same knee frequency $s=10^{-3}$~Hz and index $\alpha=2$ on both sides. The PSD amplitude rises from $A_L=1.5$ to $A_R=3.0$, giving a power ratio $R=A_R/A_L=2$ at every frequency. To generate the strain, we draw a single stationary Gaussian noise series $x[k]$ with spectrum $S_0(f)$ on a 14-day Fourier grid and retain the first seven days. We then set $n[k]=\sqrt{A[k]}\,x[k]$. The underlying fluctuations continue through the gap, while their rms amplitude increases by $\sqrt{2}$. We use the cubic profile in Eq.~\eqref{eq:hermite} inside the gap to generate the withheld simulation samples.

We remove the 56 samples in $[-580,-20)$~s relative to the injected coalescence time. This leaves 60\,424 measured samples, including the peak. Fig~\ref{fig:simulated_data} shows the full record and the waveform near the gap. We choose $C$ to give a full-week signal-to-noise ratio of 80 if the noise stays at its pre-gap level. For the same waveform with the injected power jump, the full-week ratio is 69.8 and the ratio on the observed samples is 63.7.

\subsection{Posterior comparison}\label{sec:merger}

We infer the coalescence time $t_c$, the chirp mass $\mc$, and the two noise powers. The amplitude scale, wave phase, and mass ratio are fixed. The priors are independent and uniform in $t_c-t_{c,0}$ over $\pm20$~s, in $\ln(\mc/\mc_0)$ over $\pm6\times10^{-4}$, and in each of $\ln A_L$ and $\ln A_R$ over $[\ln 0.1,\ln 40]$. All three fits interpolate the same PhenomA waveforms over the two signal parameters.

We fix $s$ and $\alpha$ and prewhiten the normalized residuals with the known shape $S_0(f)$. In this example, $s^{(0)}_{nm}=1$ and $\bm Q=\bm F\tr\bm W\tr\bm W\bm F=\bm F\tr\bm F$. The normalized likelihood and the conditional draw are therefore independent of $N_f$ on this grid. Agreement with the time-domain reference checks the gain normalization, its Jacobian, the conditional updates, and the finite-record treatment. We test nonconstant pixel weights separately below. Here we use $N_f=8$ and extend each end by 64 unobserved samples. Each sweep draws the missing normalized noise, including the end extensions, and updates all four parameters.

For the AGE comparison we use the same $N_f=8$ and the same priors~\cite{YanGuo}. Separate fits to the two observed segments give a 95\% interval for each PSD amplitude. We increase each interval's half-width by 15\% for planning and use the largest allowed power contrast to test the transition. For each trial the AGE likelihood filters the residual with the fixed reference spectrum and weights each WDM pixel by the trial power at its time. The largest adjacent-pixel change in log power across the physical gap is 0.158, above our tolerance of 0.1. Following Ref.~\cite{YanGuo}, we extend the Hermite transition to the left until it meets the tolerance. This adds 34 samples. We use a guard of $2N_f=16$ samples at each end of the expanded transition. The resulting mask spans $[-1080,140)$~s and excludes 66 additional measurements. In the AGE fit we draw the missing strain under the trial pixel variances. Each sweep includes a parameter proposal at fixed missing strain and another at fixed missing noise residual, allowing the missing signal to change with the waveform parameters.

For the time-domain reference, we form the covariance at the observed time lags from the spectrum in Eq.~\eqref{eq:simulationspectrum} on the injection grid. We solve for the Gaussian likelihood of the measured samples, including their correlations across the gap. We evaluate the posterior on a grid in $t_c$, $\ln(\mc/\mc_0)$, and $r=\ln R$. At fixed $r$ we integrate over $\ln A_L$ subject to the same priors on both powers as in the WDM fit.

\begin{table*}[t]
\caption{Fixed-phase posterior medians and central 90\% credible intervals for the near-merger gap. Normalized WDM and the exact time-domain fit use the 60424 samples outside the physical gap. The leftward AGE fit uses 60358 samples. The offsets are relative to the injected $t_{c,0}$ and $\mc_0$. The injected PSD amplitudes are $A_L=1.5$ and $A_R=3.0$.}
\label{tab:merger}
\centering
\setlength{\tabcolsep}{3pt}
\begin{ruledtabular}
\begin{tabular}{lccc}
Quantity & Normalized WDM & PW + AGE & Exact time domain\\ \hline
$t_c-t_{c,0}$ (s) & $-0.13_{-0.81}^{+0.80}$ & $-1.19_{-1.76}^{+1.74}$ & $-0.13_{-0.80}^{+0.79}$\\
$\mc-\mc_0$ ($M_\odot$) & $-15_{-59}^{+59}$ & $-19_{-58}^{+59}$ & $-15_{-59}^{+58}$\\
$A_L$ & $1.512_{-0.017}^{+0.017}$ & $1.511_{-0.017}^{+0.017}$ & $1.512_{-0.017}^{+0.017}$\\
$A_R$ & $2.998_{-0.052}^{+0.054}$ & $2.999_{-0.052}^{+0.054}$ & $2.998_{-0.052}^{+0.054}$\\
$R$ & $1.983_{-0.041}^{+0.042}$ & $1.985_{-0.042}^{+0.042}$ & $1.983_{-0.041}^{+0.042}$
\end{tabular}
\end{ruledtabular}
\end{table*}

On the physical mask, normalized WDM and the exact time-domain analysis give nearly coincident posteriors for the coalescence time, chirp mass, and both noise powers (Fig.~\ref{fig:corner} and Table~\ref{tab:merger}). Both recover the injected twofold increase in power. In this injection the noise has the same spectral shape on both sides. Normalization accounts for the change in power, and both fits use every measured cycle, including the merger peak. AGE gives similar noise-power intervals because each side still contains a long stretch of data from which to measure its power.

The timing precision depends on which cycles remain. A shift $\delta t_c$ changes the Fourier phase by $-2\pi f\,\delta t_c$ in Eq.~\eqref{eq:signalphase}. The loud, high-frequency cycles around the peak and in the early ringdown are therefore particularly sensitive to a small shift in time. Both expanded masks cover the peak, but the leftward mask ends $140$~s after it, when the ringdown is still visible in Fig.~\ref{fig:simulated_data}. The rightward mask spans $[-740,470)$~s and ends after the ringdown has largely decayed. The two masks retain nearly the same total signal-to-noise ratio, yet the exact time-domain fit gives central 90\% timing widths of $3.50$~s and $9.17$~s, respectively, compared with $1.59$~s on the physical gap.

Removing the guards shows which part of each expansion matters. The leftward transition ends before the peak. On its own it gives a timing width of $1.60$~s, so the loss of precision comes mainly from the guard on its right edge. The rightward transition already covers the peak and gives $7.75$~s even without the guards. Direct integration of the rightward AGE likelihood with the guards reproduces the $9.17$~s interval. At $N_f=4$, AGE meets the tolerance on the physical gap and recovers the reference timing width.

The chirp mass sets the rate at which the inspiral sweeps up in frequency. A small change in $\mc$ changes that rate, and the resulting phase difference accumulates over the nearly five days of inspiral retained by all three masks. Those cycles already constrain $\mc$ well. Using the same exact likelihood, even the rightward expansion broadens its 90\% interval by less than $5\%$ in this injection.

\subsection{Allowing the wave phase to vary}\label{sec:phasecheck}

A shift in $t_c$ can be partly offset by a change in the wave phase $\phi_c$. The two shifts can be distinguished across the band because a time delay changes the phase in proportion to frequency, while $\phi_c$ shifts all frequencies equally. This also allows $t_c$ to be measured to a fraction of the $10$~s sample spacing. We repeat the fit with the common phase in Eq.~\eqref{eq:signalft} free over $[-\pi,\pi)$ under a uniform prior, keeping the other priors as in Sec.~\ref{sec:merger}.

\begin{table}[tb]
\caption{Widths of the central 90\% credible intervals for the near-merger injection. WDM denotes the normalized likelihood with conditional gap fills. The last row uses the exact time-domain likelihood on the leftward AGE mask, including its guards.}\label{tab:phasewidths}
\centering
\setlength{\tabcolsep}{3pt}
\begin{ruledtabular}
\begin{tabular}{llrrr}
Fit and mask & Phase & $t_c$ (s) & $\mc$ ($M_\odot$) & $\phi_c$ (rad)\\ \hline
Exact, physical gap & Fixed & 1.59 & 117 & ---\\
Exact, physical gap & Free & 2.56 & 188 & 0.106\\
WDM, physical gap   & Free & 2.57 & 191 & 0.108\\
Exact, AGE mask     & Free & 4.37 & 197 & 0.115
\end{tabular}
\end{ruledtabular}
\end{table}

Allowing the phase to vary broadens both the timing and chirp-mass intervals (Table~\ref{tab:phasewidths}). On the physical gap, the WDM chains recover nearly the same widths as the exact fit. Applying the AGE mask to the same exact likelihood removes the measured peak. The timing interval widens appreciably, while the chirp-mass interval changes little.

To check the uncertainties, we keep the source and the physical gap fixed and draw 1000 independent noise realizations. For each record we integrate over the missing samples and obtain the five-parameter posterior by randomized importance sampling. The marginal 90\% intervals cover the injected values in 89.9--91.4\% of the records across the five parameters, consistent with the binomial scatter of 0.95 percentage points at nominal coverage. This check uses the same fixed signal amplitude and mass ratio as the original injection.

\section{Discussion and conclusions}

In this paper, we have shown how to retain all measured strain samples when the noise power changes sharply across a short gap. Our earlier AGE method smooths the transition by widening the gap. Here we remove the change in noise level before applying the WDM transform. We fit the noise power on each side along with the source parameters and use the trial noise amplitudes to rescale the measured residuals. We draw the missing noise and evaluate the wavelet likelihood in these same units, accounting for the rescaling in the likelihood.

In our simulated massive black hole binary, observations resumed just before the merger peak. The expanded AGE mask covered the peak at the coarser time resolution and broadened the coalescence-time posterior. At the finer resolution, AGE required no expansion and recovered the reference timing precision. Our method kept the measured peak at either resolution. The source and noise-power posteriors agreed closely with the exact time-domain fit, including when we allowed the wave phase to vary. 

Although the PSD was stationary on each side of the gap in our simulations, the same normalization also applies when the underlying spectrum evolves slowly through the gap. Rescaling the residuals removes the abrupt change in gain, while the WDM pixel variances can follow the remaining spectral evolution. Provided the spectrum varies little within each pixel, these time-dependent variances can be used for both the conditional fill and the likelihood. The present method still assumes that the abrupt change is a common amplitude factor across all frequencies. 

In future work, we plan to study jumps that also change the spectral shape and to test parameter recovery with simulated data for LISA, Taiji, and TianQin.

\begin{acknowledgments}
This work was supported by the China Postdoctoral Science Foundation Grant No.~2026M793675.
\end{acknowledgments}

\end{document}